\pdfoutput=1
\documentclass{article}

\usepackage{arxiv}

\usepackage[utf8]{inputenc} %
\usepackage[T1]{fontenc}    %
\usepackage[hidelinks]{hyperref} %
\usepackage{url}            %
\usepackage{booktabs}       %
\usepackage{amsmath,amsfonts,amssymb}
\usepackage{amsthm}
\usepackage{microtype}      %
\usepackage{graphicx}
\usepackage[round]{natbib}
\setcitestyle{aysep={}}
\usepackage{doi}
\usepackage{tikz}
\usetikzlibrary{arrows.meta,positioning,calc}

\usepackage{cleveref}       %

\newtheorem{theorem}{Theorem}
\newtheorem{proposition}{Proposition}
\newtheorem{corollary}{Corollary}
\newtheorem{lemma}{Lemma}

\theoremstyle{definition}

\theoremstyle{plain}

\newcommand{\NE}{\mathrm{NE}}
\newcommand{\OPT}{\mathrm{OPT}}
\newcommand{\RHI}{\textnormal{\textsc{Robust-Honesty}}}
\newcommand{\NP}{\mathrm{NP}}
\newcommand{\coNP}{\textnormal{coNP}}
\newcommand{\ind}{\mathbf{1}}
\newcommand{\closure}{\operatorname{cl}}
\newcommand{\Bad}{\mathrm{Bad}}

\renewcommand{\shorttitle}{When More Honesty Hurts}
\renewcommand{\undertitle}{}
\renewcommand{\headeright}{}
\date{}

\author{
  \href{https://orcid.org/0000-0002-1166-7578}{\includegraphics[scale=0.06]{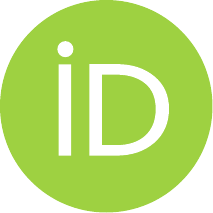}\hspace{1mm}Chi~Zhao}%
  \thanks{These authors contributed equally.}\phantom{$^{*}$}\thanks{Corresponding author.} \\
  \texttt{chi.zhao@spbu.ru}
  \And
  \href{https://orcid.org/0009-0003-6208-1467}{\includegraphics[scale=0.06]{orcid.pdf}\hspace{1mm}Anastasiia~Chelnokova}%
  \footnotemark[1] \\
  \texttt{st133927@student.spbu.ru}
  \AND
  \mdseries Saint Petersburg State University \\
  7/9 Universitetskaya nab., Saint Petersburg, 199034, Russia
}

\hypersetup{
  pdftitle={When More Honesty Hurts: Robust Interventions in Public-Private Opinion Networks},
  pdfauthor={Chi Zhao, Anastasiia Chelnokova},
}

\title{When More Honesty Hurts:\\Robust Interventions in Public--Private Opinion Networks}

\begin{document}
\maketitle
\suppressfloats[t]

\begin{abstract}
Because of social pressure, people may publicly express opinions that differ from what they privately believe. We study a binary network game in which a planner selects at most $k$ agents and requires them to express their private opinions, aiming to limit public--private disagreement in every pure Nash equilibrium. If no disagreement is allowed, the problem reduces exactly to two independent threshold-cascade problems, one within each private-opinion group. The two minimum intervention sizes add, and the corresponding activation orders provide short, checkable certificates. If some disagreement is allowed, however, selecting one more agent can increase the worst-case disagreement, and a worst equilibrium need not be either of the two extreme equilibria, even on a tree. The two extreme equilibria nevertheless provide bounds within a factor of two. The upper bound is exact when selected agents cover every positive-weight network link connecting agents with opposite private opinions; under this condition, further selections cannot hurt. Deciding whether a fixed intervention keeps the worst-case disagreement within a tolerance (auditing) is \coNP-complete on general graphs. On an unweighted tree, we audit a fixed intervention in $O(\sum_v\deg(v)^2)$ time and select an optimal intervention in polynomial time. General selection is $\Sigma_2^P$-complete and is fixed-parameter tractable parameterized by maximum degree, treewidth, and mismatch tolerance.
\end{abstract}

\section{Introduction}

Individuals frequently maintain a private opinion while publicly expressing a different one. Such divergence appears in pluralistic ignorance, preference falsification~\citep{kuran1995private}, organizational conformity, and online social interaction. Models with private and expressed opinions have therefore been studied using continuous-valued dynamics~\citep{ye2019private}, voter processes~\citep{gastner2018consensus,zhao2024opinion}, and coupled action--opinion games~\citep{dehghani2023coevolution}. A natural intervention is to enable or require selected individuals to express their private opinions. The algorithmic question is subtle: which individuals should be selected, and what guarantee survives when the resulting game has multiple equilibria?

A planner selects up to $k$ agents whose public opinions must match their private opinions, minimizing the worst-case total public--private disagreement over all pure equilibria. We study this on a two-layer network. Each agent has a fixed binary private opinion and chooses a binary public opinion, which is its action in the game. A private layer aggregates self-conviction and trusted private signals; an undirected public layer creates strategic incentives to conform. An intervention pins selected public actions to their corresponding private opinions, and no favorable equilibrium selection rule is assumed. \emph{Auditing} a fixed intervention means computing its worst-case disagreement, or deciding whether it is within a tolerance.

This robust objective connects opinion dynamics, algorithmic game theory, and interpretable network intervention. It also differs from classical influence maximization~\citep{kempe2003maximizing}. Progressive diffusion is monotone by construction, whereas an equilibrium may disappear when a node is pinned and a previously unstable, worse equilibrium may become stable. The heterogeneous private target further makes Hamming mismatch nonmonotone along the equilibrium order.

\paragraph{Contributions.}
Our results identify a structural boundary between exact and approximate alignment.
\begin{itemize}
    \item We reduce the two-layer model to an effective private field and prove exact-potential and extremal-equilibrium structure. Least and greatest equilibria, and hence unique full alignment for a fixed intervention, are computable in linear time.
    \item We prove that unique full alignment is equivalent to two independent strict threshold cascades, one on each same-private-opinion induced public graph. This yields an additive decomposition of the optimal intervention and linear-size success or failure certificates.
    \item Through this equivalence, the complexity of exact alignment follows from known results on threshold cascades: NP-hardness and logarithmic inapproximability for strict-majority dynamic monopolies, and linear-time algorithms on unweighted forests and block-cactus graphs.
    \item For partial alignment, two extremal sweeps give a tight factor-two sandwich bound. The upper bound is exact when the selected set covers the cross-sign public interface, where the worst-case mismatch becomes two monotone closures; a minimum such interface cover is polynomial-time computable. Without this condition, an added pin can worsen that mismatch and a unique worst equilibrium can be non-extremal, even on small trees.
    \item Fixed-intervention auditing is \coNP-complete even on tie-free, unweighted cubic bipartite public graphs. On unweighted public trees, we audit a fixed intervention in $O(\sum_v\deg(v)^2)$ time and select an optimal intervention in polynomial time. General selection is $\Sigma_2^P$-complete; it is fixed-parameter tractable (FPT) in maximum degree, treewidth, and tolerance, and slice-wise polynomial (XP) in degree and treewidth alone.
\end{itemize}

\paragraph{Related work.}
Private and expressed opinions were coupled as continuous-valued states in a discrete-time model by \citet{ye2019private}; binary opinions on a network go back to the voter model~\citep{holley1975ergodic}, in which every agent expresses publicly. Public and internal binary opinions were separated into two layers by the concealed-voter model~\citep{gastner2018consensus,gastner2019impact}, whose internal layer has no edges, so concealed opinions never interact directly; \citet{zhao2024opinion} added that interaction, and centrality on the same architecture is studied by \citet{zhao2026centrality}. Recent work models pluralistic ignorance through Pareto-improvement dynamics and truth seeding~\citep{luo2025pluralistic}. Unlike these dynamical models, we optimize a hard intervention against all equilibria under heterogeneous private targets. Discrete preference games already combine a fixed private opinion with network coordination~\citep{chierichetti2013discrete}, also with player-specific stubbornness~\citep{auletta2016discrete}; their anchored games fix given nodes, whereas we choose which agents to pin, robustly and under a budget. Susceptibility interventions in Friedkin--Johnsen dynamics can also produce non-submodular objectives~\citep{abebe2018susceptibility}, but involve a unique continuous outcome rather than adversarial equilibrium selection. Robust treatment targeting in strategic-complements games uses maximin welfare and greedy allocation~\citep{wang2024robust}; our treatments restrict action sets, and our heterogeneous alignment objective is nonmonotone.

Two antecedents are closest along complementary axes. \citet{haque2021persistence} force up to $k$ agents to one pro-vaccine action and minimize anti-vaccine agents in the worst pure Nash equilibrium; locally, that equilibrium is an extremal threshold closure, and selection is NP-complete via Target Set Selection. Our mixed-sign targets instead permit non-extremal worst equilibria and harmful added pins, with \coNP-complete auditing and $\Sigma_2^P$-complete selection. Structurally, binary supermodular targeting~\citep{durand2020controlling,como2022optimal} forces a minimum set to $+1$ and controls the greatest equilibrium by a monotone path. Our single-sign, tie-free case recovers this condition, but their path may use payoff-neutral moves whereas we eliminate every weak equilibrium. If each public action is measured as agreement with the agent's own private opinion, cross-sign edges become strategic substitutes, precluding the same one-directional argument. \citet{kempe2020inducing} edit edges within a budget so that at least one equilibrium has a desired form; we bound mismatch in every equilibrium. Taxes in Boolean games can make every equilibrium satisfy a goal, a $\Sigma_2^P$-complete strong-implementation problem~\citep{wooldridge2013incentive}; our pins instead fix at most $k$ public actions.

One-directional coordination cascades are related to cohesiveness~\citep{morris2000contagion}, Target Set Selection, and irreversible dynamic monopolies~\citep{chen2009approximability,chang2010irreversible,chiang2013target}. We use the exact-alignment correspondence to transfer complexity bounds, not as new Target Set Selection results. The correspondence stops at heterogeneous partial alignment. Structurally, graphical-game equilibria depend on closed neighborhoods; recent fine-grained results show that degree dependence cannot generally be discarded from treewidth-based algorithms~\citep{lampis2026graphical}. Pure equilibria of one given graphical game can be found in polynomial time when neighborhoods are small and the interaction structure has bounded width~\citep{gottlob2005pure}; our bounded-width algorithm uses such standard tools, but must choose pins that work for every equilibrium.

Binary-action coordination games are canonical supermodular games, whose equilibrium sets admit extremal fixed points~\citep{topkis1998supermodularity}. Our unary private fields preserve strategic complements, while symmetric public weights additionally give an exact potential in the sense of \citet{monderer1996potential}. We exploit both structures: the potential guarantees existence and improvement convergence, whereas isotonicity exposes extremal equilibria. The distinction becomes essential because the planner evaluates distance to the mixed-sign vector $p$, not an increasing welfare function.

Network pinning is also related to stubborn-agent and control models~\citep{friedkin1990social,yildiz2013binary}. They typically fix designated values and study a limiting trajectory or distribution. Here each pin is individualized---its value is $p_i$---and the guarantee ranges over all stable public profiles. This combination is why a locally truthful pin can worsen the robust global objective.

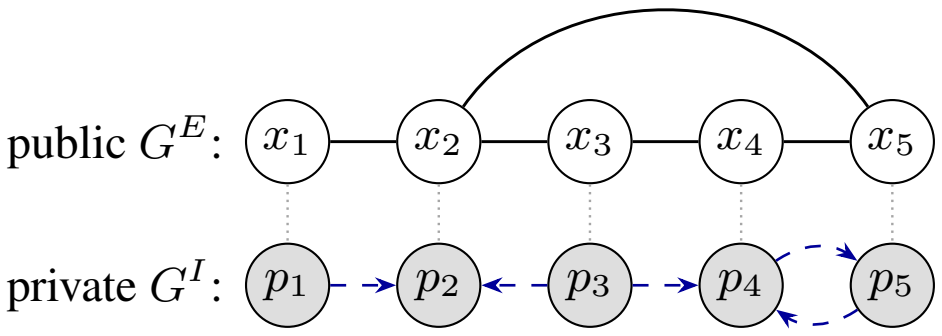
\begin{figure}[t]
\centering
\begin{tikzpicture}[
  xnode/.style={circle,draw=black,fill=white,minimum size=5.5mm,inner sep=0pt,font=\small},
  pnode/.style={circle,draw=black,fill=black!13,minimum size=5.5mm,inner sep=0pt,font=\small},
  ext/.style={line width=.55pt},
  int/.style={blue!60!black,dashed,-{Stealth[length=1.4mm]},line width=.5pt},
  rep/.style={black!35,densely dotted,line width=.45pt}
]
\foreach \i/\x in {1/0,2/1.0,3/2.0,4/3.0,5/4.0}{
  \node[xnode] (x\i) at (\x,.95) {$x_{\i}$};
  \node[pnode] (p\i) at (\x,0) {$p_{\i}$};
  \draw[rep] (x\i)--(p\i);
}
\draw[ext] (x1)--(x2)--(x3)--(x4)--(x5);
\draw[ext] (x2) to[out=55,in=125] (x5);
\draw[int] (p1)--(p2);
\draw[int] (p3)--(p2);
\draw[int] (p3)--(p4);
\draw[int] (p4) to[bend left=35] (p5);
\draw[int] (p5) to[bend left=35] (p4);
\node[font=\small,anchor=east] at (-.3,.95) {public $G^E$:};
\node[font=\small,anchor=east] at (-.3,0) {private $G^I$:};
\end{tikzpicture}
\caption{Two-layer model. Public opinions (top) interact strategically; private opinions (bottom) never change. An arrow from $p_i$ to $p_j$ means that $i$ knows $p_j$.}
\label{fig:model}
\end{figure}

\section{Model and Equilibrium Structure}

Let $V=\{1,\ldots,n\}$. Agent $i$ has a private opinion $p_i\in\{-1,+1\}$ and chooses a public opinion $x_i\in\{-1,+1\}$. Public influence is an undirected weighted graph $G^E=(V,E^E,w)$ with $w_{ij}=w_{ji}\geq0$. Private communication is a possibly directed weighted graph $G^I=(V,E^I,u)$ with $u_{ij}\geq0$, and self-dissonance has weight $\alpha_i\geq0$. For an unforced agent, the cost is
\begin{align}
c_i(x;p)={}&\alpha_i\ind[x_i\ne p_i]
+\sum_{j:(i,j)\in E^I}u_{ij}\ind[x_i\ne p_j] \notag\\
&+\sum_{j:\{i,j\}\in E^E}w_{ij}\ind[x_i\ne x_j]. \label{eq:cost}
\end{align}
The terms capture self-dissonance, trusted private signals, and public conformity. An arc $(i,j)\in E^I$ means that $i$ knows $j$'s private opinion, as close friends may share their true opinions; trusted contacts who privately disagree can thus pull $i$ away from its own opinion. Setting $u=0$ removes this term, and Propositions~\ref{prop:paradox} and~\ref{prop:interior} still hold. A \emph{private-alignment pin}, called an honesty intervention for brevity, is a set $S\subseteq V$: each $i\in S$ is restricted to $x_i=p_i$, while $i\notin S$ keeps both actions. The formal term is deliberately neutral: private alignment need not imply a moral duty to disclose.

Define the effective private and total local fields
\begin{equation}
b_i=\alpha_i p_i+\sum_{j:(i,j)\in E^I}u_{ij}p_j,
\qquad H_i(x)=b_i+\sum_{j\in N_i^E}w_{ij}x_j. \label{eq:field}
\end{equation}
A direct calculation gives
\begin{equation}
c_i(-x_i,x_{-i};p)-c_i(x_i,x_{-i};p)=x_iH_i(x). \label{eq:br}
\end{equation}
Thus an unforced $i$ best responds exactly when $x_iH_i(x)\geq0$; equality makes both actions best responses.

For $S$, let $\NE(S)$ be the set of pure Nash equilibria of the restricted game, in which unpinned agents best respond and pinned agents have no other action. Let $D(x,p)=\sum_i\ind[x_i\ne p_i]$ be the public--private mismatch, or total disagreement. We study
\begin{equation}
W(S)=\max_{x\in\NE(S)}D(x,p). \label{eq:worst}
\end{equation}
The decision problem \RHI{} takes a budget $k$ and a tolerance $B$, and asks whether some $|S|\leq k$ satisfies $W(S)\leq B$. Exact alignment is the case $B=0$.

All weights and fields are rational numbers represented in binary; multiplying by a common denominator lets the algorithms use integers without changing best responses. Running times count arithmetic operations. Every number used has polynomially many bits, so counting bit operations instead multiplies each bound by at most a polynomial factor. Our tie convention is weak Nash stability: if $H_i(x)=0$, either public action is permitted. Pins are feasibility constraints, so a pinned agent need not satisfy the best-response inequality it would face without intervention. These two details matter for both the strict threshold in~\eqref{eq:threshold} and the complexity certificate. Because every coordinate has positive mismatch cost, $W(S)=0$ means that $p$ is the only equilibrium, not merely that $p$ is one equilibrium.

The layer asymmetry in Figure~\ref{fig:model} is deliberate. A private arc $(i,j)$, which may be one-way, couples $x_i$ to the constant $p_j$ and contributes only to $b_i$. Public links instead couple two endogenous actions, and reciprocal conformity $w_{ij}=w_{ji}$ makes each a bilateral coordination term. Symmetry yields the exact potential below; nonnegativity yields strategic complements and isotone sweeps. Directed public influence may keep complementarity but generally loses the exact potential, and is outside our theorem boundary.

\begin{proposition}[Potential and existence]\label{prop:potential}
For every $S$, the restricted game is an exact potential game and has a pure equilibrium. Every strict best-response path terminates.
\end{proposition}
\begin{proof}
On the feasible profiles $x_i=p_i$ for $i\in S$, define
\begin{align*}
\Phi_S(x)={}&\sum_i\alpha_i\ind[x_i\ne p_i]
+\sum_i\sum_{j:(i,j)\in E^I}u_{ij}\ind[x_i\ne p_j]\\
&+\sum_{\{i,j\}\in E^E}w_{ij}\ind[x_i\ne x_j].
\end{align*}
When an unforced $i$ deviates, only its two unary components and public edges incident to $i$ change. These are precisely the terms of $c_i$, so the potential difference equals the cost difference. A global minimizer of the finite potential is a pure equilibrium, and every strict best response decreases $\Phi_S$.
\end{proof}

Order profiles componentwise with $-1<+1$. Let $F^-_S$ select $-1$ on a tie and $F^+_S$ select $+1$ on a tie, while retaining every pin. Nonnegative public weights make both maps isotone.

\begin{proposition}[Extremal equilibria]\label{prop:extremal}
Iterating $F^-_S$ from the feasible bottom profile reaches the least equilibrium $x^-(S)$; iterating $F^+_S$ from the feasible top profile reaches the greatest equilibrium $x^+(S)$. In unweighted graphs both are computable in $O(n+m)$ time. Moreover, $p$ is the unique equilibrium iff $x^-(S)=x^+(S)=p$.
\end{proposition}
\begin{proof}
Public weights are nonnegative, hence increasing any neighbor action cannot decrease $H_i$; both selections are isotone. Let $\bot_S$ use the pins and action $-1$ elsewhere. Since $\bot_S\leq F^-_S(\bot_S)$, successive iterates are nondecreasing and reach a fixed point $z$. This fixed point is an equilibrium. If $y$ is any equilibrium, then $F^-_S(y)\leq y$: only a tied coordinate with $y_i=+1$ can be lowered. Starting from $\bot_S\leq y$, isotonicity and induction give $(F^-_S)^t(\bot_S)\leq y$ for every $t$, hence $z\leq y$. Thus $z=x^-(S)$. The upper statement is symmetric.

In an unweighted graph, initialize each field and place a vertex in a queue when a neighbor flip changes its selected best response. Every coordinate flips at most once, and every edge is processed at most twice, giving $O(n+m)$. Finally, every equilibrium lies between the least and greatest ones. They coincide exactly when the equilibrium is unique; if that common profile is $p$, full alignment is unique.
\end{proof}

The proof also separates two notions sometimes conflated in intervention models. Potentiality guarantees that some equilibrium exists after every intervention; strategic complementarity identifies its extremal range. Neither property implies that Hamming distance from a heterogeneous target is optimized at an endpoint, as Proposition~\ref{prop:interior} will show.

\begin{proposition}[Directional comparative statics]\label{prop:directional}
Let $S\subseteq T$. If every newly pinned agent $i\in T\setminus S$ has $p_i=+1$, then
\[
x^-(S)\leq x^-(T)\quad\text{and}\quad x^+(S)\leq x^+(T).
\]
If every newly pinned agent has $p_i=-1$, both inequalities reverse.
\end{proposition}
\begin{proof}
Suppose the new pins are positive. Their selected action changes from an endogenous value to $+1$, while every other local best-response map is unchanged and isotone in its neighbors. The feasible bottom profile for $T$ is no lower than that for $S$, and at every pair $x\leq y$ the lower selections satisfy $F^-_S(x)\leq F^-_T(y)$. Induction through the two lower sweeps gives $x^-(S)\leq x^-(T)$. The same comparison from the feasible top profiles applies to $F^+$ and gives the greatest-equilibrium inequality. Global sign reversal proves the negative case.
\end{proof}

Proposition~\ref{prop:directional} locates the source of the paradox developed below. A truthful positive pin shifts the equilibrium interval upward and a truthful negative pin shifts it downward, exactly as strategic complementarity predicts. Yet mismatch from $p$ rewards an upward move on $V_+$ and penalizes it on $V_-$; the robust objective can therefore worsen even when the equilibrium correspondence moves in a single action-lattice direction.

\section{Exact Alignment as Two Threshold Cascades}

For $\sigma\in\{-1,+1\}$ let $V_\sigma=\{i:p_i=\sigma\}$. Define the aligned private field and public weighted degree
\begin{equation}
a_i=p_ib_i=\alpha_i+\sum_{j:(i,j)\in E^I}u_{ij}p_ip_j,
\qquad d_i=\sum_{j\in N_i^E}w_{ij}. \label{eq:aligned}
\end{equation}
For each sign $\sigma$, start a progressive process on $G^E[V_\sigma]$ from the seed set $A_0=S\cap V_\sigma$. An inactive $i\in V_\sigma$ activates when
\begin{equation}
\sum_{j\in A_t\cap N_i^E}w_{ij}>\frac{d_i-a_i}{2}. \label{eq:threshold}
\end{equation}
Activated nodes remain active. Let $\closure_\sigma(S)$ be the final set. In an unweighted graph the integer threshold is
\begin{equation}
\tau_i=\max\left\{0,\left\lfloor\frac{d_i-a_i}{2}\right\rfloor+1\right\}. \label{eq:intthreshold}
\end{equation}
Notice that $d_i$ counts all public neighbors, including agents with the opposite private opinion. Cross-sign edges therefore increase the same-sign support needed for an unforced agent to become irrevocably aligned.

Write $h_i=(d_i-a_i)/2$. A node with $h_i<0$ activates without same-sign support, and a node whose $h_i$ is at least its same-sign public weight activates only as a seed; thus $a_i>d_i$ for every $i$ certifies that no intervention is needed. Both claims follow from~\eqref{eq:threshold}, because the same-sign support of $i$ always lies between $0$ and its same-sign public weight. By Theorem~\ref{thm:decomp} below, every exact-alignment intervention contains each node of the second kind.

The proof of Theorem~\ref{thm:decomp} uses the following identity.

\begin{lemma}[Field identity]\label{lem:fieldidentity}
Suppose every opposite-sign agent publicly takes $-\sigma$, while a same-sign set $A$ takes $\sigma$ and the remaining same-sign agents take $-\sigma$. For an inactive $i\in V_\sigma$,
\[
\sigma H_i(x)=a_i+2\sum_{j\in A\cap N_i^E}w_{ij}-d_i.
\]
Consequently $\sigma$ is a strict best response exactly when~\eqref{eq:threshold} holds.
\end{lemma}
\begin{proof}
Multiply~\eqref{eq:field} by $\sigma=p_i$. An active same-sign neighbor contributes $+w_{ij}$. Every other neighbor contributes $-w_{ij}$ under the stated profile. Starting from $-d_i$ and adding twice the weight of active same-sign neighbors yields the identity. Strict positivity is equivalent to~\eqref{eq:threshold}.
\end{proof}

\begin{theorem}[Two-sided target-set characterization]\label{thm:decomp}
An intervention $S$ makes $p$ the unique pure equilibrium if and only if
\begin{equation}
\closure_+(S)=V_+\quad\text{and}\quad \closure_-(S)=V_-.
\end{equation}
Let $\OPT$ denote the minimum size of an exact-alignment intervention and $\OPT_\sigma$ the minimum target-set size in the sign-$\sigma$ process. Consequently,
$\OPT=\OPT_++\OPT_-$.
\end{theorem}

\begin{proof}
Assume both closures are complete. Every unpinned vertex enters its sign's order with strict surplus. Same-sign support only increases afterwards, so at the terminal profile $p$ every unpinned $i$ strictly prefers $p_i$. Hence $p$ is an equilibrium.

Consider the lower sweep. Negative vertices start at their private action $-1$. While they remain there and positive coordinates move upward, the field $H_i$ of a negative vertex can only increase. Its least favorable point for action $-1$ is therefore the final profile $p$. Strict optimality at $p$ implies that no negative vertex moves during the lower sweep. Lemma~\ref{lem:fieldidentity} now shows that the positive flips occur exactly in a valid positive activation order. Completeness of the positive closure makes the lower sweep end at $p$. The global sign-reversed argument makes the upper sweep follow the negative activation order and end at $p$. Proposition~\ref{prop:extremal} proves uniqueness.

Conversely, suppose $p$ is unique. Both extremal sweeps end at $p$. A negative coordinate starts and ends at $-1$ in the nondecreasing lower sweep, so it never changes. Lemma~\ref{lem:fieldidentity} turns the order of positive flips into an activation order that reaches every positive vertex. In the nonincreasing upper sweep, every positive coordinate stays fixed and the negative flips yield a complete negative activation order.

The two feasibility conditions use disjoint seed sets $S\cap V_+$ and $S\cap V_-$. Their thresholds are fixed by~\eqref{eq:aligned}, including the effect of every cross-sign public edge through $d_i$. An additive intervention objective therefore separates, and the two optimal values add.
\end{proof}

The strict inequality in~\eqref{eq:threshold} is essential under weak Nash stability. A payoff-neutral flip would leave the old action a best response, which can sustain another equilibrium.

\begin{figure}[t]
\centering
\begin{tikzpicture}[
  v/.style={circle,draw,minimum size=5mm,inner sep=0pt,font=\small},
  privateNeg/.style={v,fill=black!18},
  privatePos/.style={v,fill=white},
  pin/.style={double,double distance=.7pt,very thick},
  edge/.style={line width=.45pt}
]
\node[privateNeg,pin] (a0) at (0,0) {0};
\node[privatePos] (a1) at (.85,0) {1};
\node[privatePos] (a2) at (1.7,0) {2};
\node[privatePos,pin] (a3) at (0,.75) {3};
\node[privatePos,pin] (a4) at (0,-.75) {4};
\draw[edge] (a0)--(a1)--(a2); \draw[edge] (a0)--(a3); \draw[edge] (a0)--(a4);
\node[font=\small,anchor=west] at (2.25,.66) {white: $p_i=+1$};
\node[font=\small,anchor=west] at (2.25,.22) {gray: $p_i=-1$};
\node[font=\small,anchor=west] at (2.25,-.22) {double ring: pinned};
\node[font=\small,anchor=west] at (2.25,-.66) {bad equilibrium: $(-,-,-,+,+)$};
\end{tikzpicture}
\caption{The paradox of Proposition~\ref{prop:paradox}. Pinning nodes $3,4$ gives a unique, all-positive equilibrium; also pinning hub $0$ creates the bad equilibrium shown.}
\label{fig:paradox}
\end{figure}
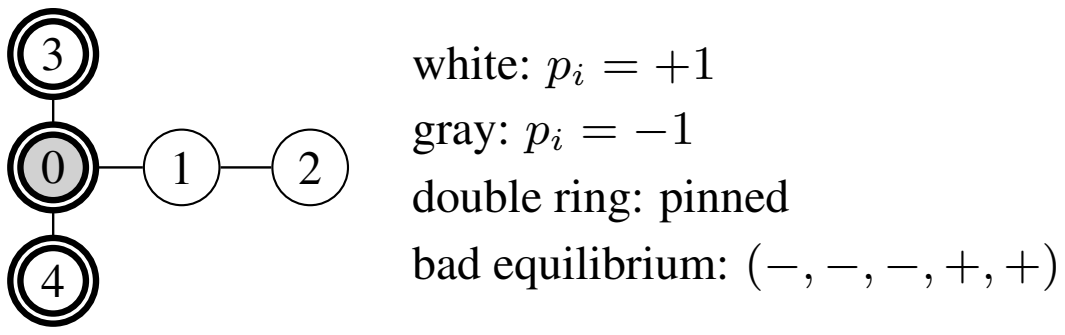

\paragraph{Running example.}
Consider the five-node tree in Figure~\ref{fig:paradox}, used later in Proposition~\ref{prop:paradox}: its edges are $01,03,04,12$, its private profile is $(-,+,+,+,+)$, the private layer is empty, and every $\alpha_i=1/2$. Equation~\eqref{eq:intthreshold} gives $\tau_0=2$ and $\tau_i=1$ for $i\ne0$. The negative induced graph contains only the isolated node $0$, so $0$ must be seeded. In the positive induced graph, nodes $3$ and $4$ are isolated and must also be seeded, while edge $12$ needs either endpoint. Hence the minimum exact-alignment intervention has size four, for example $\{0,1,3,4\}$. The example makes the cross-sign penalty concrete: although nodes $3$ and $4$ publicly neighbor node $0$, their opposite private sign means that they provide no progressive positive support.

\begin{corollary}[Monotonicity at exact alignment]\label{cor:zeromonotone}
If $W(S)=0$, then $W(S')=0$ for every $S'\supseteq S$.
\end{corollary}
\begin{proof}
Adding seeds can only enlarge each progressive closure. Theorem~\ref{thm:decomp} therefore preserves completeness of both closures.
\end{proof}

Corollary~\ref{cor:zeromonotone} applies only to the zero level set of $W$. It does not say that the integer-valued function $W(S)$ is monotone before exact alignment is reached; Proposition~\ref{prop:paradox} shows the contrary.

\paragraph{Explanation certificates.}
Theorem~\ref{thm:decomp} yields certificates checkable in $O(n+m)$ time. For a successful intervention, let $P_i$ be the same-sign neighbors already active when an unseeded agent $i$ activates. The record
\[
\mathcal{C}_i=\bigl(p_i,\ h_i,\ P_i,\ \gamma_i\bigr),\qquad
\gamma_i=\sum_{j\in P_i}w_{ij}-h_i>0,
\]
explains why honesty becomes irreversible for $i$; seeds are labeled as externally enabled. The two activation orders with these records form a success certificate. A verifier initializes same-sign support from $S\cap V_\sigma$, repeatedly removes a vertex whose support exceeds $h_i$, and updates only its same-sign neighbors. If some vertices remain, each records its unmet inequality, and the associated extremal sweep returns a concrete equilibrium other than $p$; together they form a failure certificate. These certificates prove validity, not optimality. They do not in general show that no smaller set succeeds; such an optimality certificate would conflict with the NP-hardness below. The surplus $\gamma_i$ is also a robustness radius. With the public layer fixed, the same orders remain valid if each $a_i$ changes to some $a_i'>a_i-2\gamma_i$, and lowering a cross-sign public weight preserves every certificate.

In the procedure above, each vertex is removed at most once and each same-sign edge is processed at most twice. Together with computing $d_i$, the procedure takes $O(n+m)$ arithmetic operations. To check a success certificate, a verifier need not simulate strategic dynamics; it only checks seed membership, predecessor ordering, and $\gamma_i>0$. A failure certificate is checked directly, because its equilibrium respects the pins and has a nonnegative margin $x_iH_i(x)$ at every unpinned agent. For the robustness radius, changing $a_i$ to $a_i'$ changes $h_i$ by $(a_i-a_i')/2$, so $a_i'>a_i-2\gamma_i$ keeps the predecessor support of $i$ strictly above its new threshold. A cross-sign public edge contributes to $d_i$ but never to same-sign predecessor support, so lowering its weight lowers the thresholds of both endpoints.

\begin{corollary}[Complexity]\label{cor:hardness}
Minimum exact-alignment intervention is NP-complete even when the private layer is empty, the public graph is unweighted and undirected, and every $p_i=+1$ and $\alpha_i=0$. Unless $\NP\subseteq\mathrm{TIME}(n^{O(\log\log n)})$, it has no polynomial $((1/2-\epsilon)\ln n)$-approximation for any $\epsilon>0$, even on bipartite graphs of diameter at most eight. On unweighted forests and block-cactus public graphs---those whose blocks are cliques or cycles---it is solvable in linear time for arbitrary private layers.
\end{corollary}
\begin{proof}
Given $S$, the two closures verify exact alignment in linear time, so the decision version is in NP. Under the restricted setting,~\eqref{eq:threshold} is the irreversible strict-majority rule. The hardness and inapproximability follow from \citet{chang2010irreversible}. For unweighted forests and block-cactus graphs, each sign-induced graph remains in the class, with integer thresholds~\eqref{eq:intthreshold}. The linear-time algorithm of \citet{chiang2013target} counts active neighbors and allows arbitrary integer thresholds; apply it to each component separately and combine the solutions using Theorem~\ref{thm:decomp}.
\end{proof}

\section{The Cross-Sign Boundary for Partial Alignment}

For a profile $x$, let $D_+(x)$ count positive-target vertices using $-1$, and let $D_-(x)$ count negative-target vertices using $+1$. Define
\begin{align*}
L(S)&=\max\{D(x^-(S),p),D(x^+(S),p)\},\\
U(S)&=D_+(x^-(S))+D_-(x^+(S)).
\end{align*}
Let $E^\times=\{\{i,j\}\in E^E:p_i\ne p_j,\ w_{ij}>0\}$ be the cross-sign public interface.

\begin{theorem}[Extremal audit and interface exactness]\label{thm:interface}
For every $S$,
\begin{equation}
L(S)\leq W(S)\leq U(S)\leq2L(S).\label{eq:sandwich}
\end{equation}
The factor two is tight. If $S$ is a vertex cover of $E^\times$, then
\begin{equation}
W(S)=U(S)=n-|\closure_+(S)|-|\closure_-(S)|,\label{eq:interface}
\end{equation}
and $W(T)\leq W(S)$ for every $T\supseteq S$.
\end{theorem}
\begin{proof}
Write $P^\pm=D_+(x^\pm)$ and $N^\pm=D_-(x^\pm)$, so that $L=\max\{P^-+N^-,P^++N^+\}$ and $U=P^-+N^+$.

Every equilibrium $x$ satisfies $x^-\leq x\leq x^+$. A positive-target error $x_i=-1$ therefore implies $x_i^-=-1$, so $D_+(x)\leq P^-$. A negative-target error $x_i=+1$ implies $x_i^+=+1$, so $D_-(x)\leq N^+$. Hence $W\leq U$. Both extremal profiles are equilibria, giving $L\leq W$. Finally,
\[
U=P^-+N^+
\leq(P^-+N^-)+(P^++N^+)
\leq2L.
\]

Now suppose $S$ covers $E^\times$ and put $y_i=p_ix_i$. Every pin fixes $y_i=+1$. For an unpinned vertex, absorb pinned-neighbor contributions into
\[
\widehat a_i=a_i+\sum_{j\in S\cap N_i^E}w_{ij}p_ip_j.
\]
Direct substitution into~\eqref{eq:field} gives
\[
x_iH_i(x)=y_i\left(\widehat a_i+
\sum_{j\in N_i^E\setminus S}w_{ij}p_ip_jy_j\right).
\]
Because $S$ covers every positive-weight cross-sign edge, each free--free edge has $p_ip_j=+1$. The residual game in $y$ is therefore a binary strategic-complements game whose target is all positive. The number of mismatches is exactly $|\{i:y_i=-1\}|$, an antitone function, so its maximum is attained at the least $y$-equilibrium.

Start its lower sweep with pins positive and all free variables negative. Multiplying the local field by $p_i$ shows that an inactive free $i$ flips exactly when
\[
\sum_{j\in A\cap N_i^E:\,p_j=p_i}w_{ij}>\frac{d_i-a_i}{2},
\]
where $A$ contains the pinned and previously activated same-sign vertices. Cross-sign neighbors are pinned and contribute the baseline negative term; same-sign pins contribute active support. Thus the positive coordinates of the least $y$-equilibrium are precisely $\closure_+(S)\cup\closure_-(S)$. This proves the closure formula.

Mapping this equilibrium back gives the hybrid profile that uses the positive-target part of $x^-$ and the negative-target part of $x^+$. It realizes $P^-+N^+=U$, proving exactness. Every $T\supseteq S$ remains a cover, and adding seeds enlarges both closures, proving monotonicity. Proposition~\ref{prop:interior} shows that the factor two is tight.
\end{proof}

Thus $L$ is an NP-verifiable bicriteria surrogate: robust feasibility at tolerance $B$ implies $L(S)\leq B$, while $L(S)\leq B$ certifies $W(S)\leq2B$. Consequently, if $S_L$ minimizes $L$ and $S^*$ minimizes $W$ under the same budget, then $W(S_L)\leq2L(S_L)\leq2L(S^*)\leq2W(S^*)$. The sandwich, and with it this factor two, also holds with positive mismatch losses in place of unit counts; the proof is the same with weighted sums. The graph $(V,E^\times)$ is bipartite with sides $V_+$ and $V_-$. Hence a minimum interface cover, or a minimum additional cover after existing pins, is polynomial-time computable by bipartite matching. If $E^\times=\varnothing$, every tolerance level is progressive, although combining opposite-sign components can still make the worst equilibrium non-extremal.

\begin{proposition}[Honesty-intervention paradox]\label{prop:paradox}
There is an unweighted public tree with an empty private layer and common $\alpha_i=1/2$ for which $S\subset S'$ but $W(S')>W(S)$.
\end{proposition}
\begin{proof}
Take the instance in Figure~\ref{fig:paradox}:
\[
\begin{gathered}
V=\{0,\ldots,4\},\qquad p=(-,+,+,+,+),\\
E^E=\bigl\{\{0,1\},\{0,3\},\{0,4\},\{1,2\}\bigr\}.
\end{gathered}
\]
For $S=\{3,4\}$, pins $3,4$ are positive. Even if node $1$ is negative, node $0$ has field $-1/2+x_1+x_3+x_4\geq1/2$, so it must be positive. Then node $1$ has field $1/2+x_0+x_2\geq1/2$, and finally node $2$ strictly chooses positive. Thus the unique equilibrium is $(+,+,+,+,+)$ and $W(S)=1$.

After also forcing node $0$, let $S'=\{0,3,4\}$. The remaining edge $12$ has two stable configurations. If $x_2=+1$, node $1$ has field $1/2-1+1=1/2$; if $x_2=-1$, its field is $-3/2$. Node $2$ likewise follows $x_1$ because its field is $1/2+x_1$. Hence the only equilibria are $p$ and $(-,-,-,+,+)$, and $W(S')=2$. Truthful revelation by the dissenting hub stabilizes dishonest coordination downstream.
\end{proof}

Table~\ref{tab:paradox} lists every equilibrium of both interventions, with the margins $x_iH_i(x)$ of the unpinned agents.

\begin{table}[tbp]
\centering
\begin{tabular}{@{}lllcc@{}}
\toprule
$S$ & equilibrium $x$ & unpinned margins $x_iH_i(x)$ & $D(x,p)$ & worst \\
\midrule
$\{3,4\}$ & $(+,+,+,+,+)$ & $(5/2,5/2,3/2)$ on $0,1,2$ & 1 & yes \\
\addlinespace
$\{0,3,4\}$ & $(-,+,+,+,+)=p$ & $(1/2,3/2)$ on $1,2$ & 0 & no \\
$\{0,3,4\}$ & $(-,-,-,+,+)$ & $(3/2,1/2)$ on $1,2$ & 2 & yes \\
\bottomrule
\end{tabular}
\caption{Complete equilibrium audit for the five-node paradox.}
\label{tab:paradox}
\end{table}

\begin{proposition}[The worst equilibrium can be interior]\label{prop:interior}
There is an unweighted public tree with an empty private layer and common $\alpha_i=1/2$ whose unique worst-mismatch equilibrium is non-extremal and satisfies $W(\varnothing)=2L(\varnothing)$.
\end{proposition}
\begin{proof}
Take $p=(-,+,+,+,-,-)$, no pins, and
\[
E^E=\bigl\{\{0,1\},\{0,4\},\{0,5\},\{1,2\},\{1,3\}\bigr\}.
\]
The four equilibria are
\begin{align*}
x^-&=(-,-,-,-,-,-), & D(x^-,p)&=3,\\
x^1&=(-,+,+,+,-,-)=p, & D(x^1,p)&=0,\\
x^2&=(+,-,-,-,+,+)=-p, & D(x^2,p)&=6,\\
x^+&=(+,+,+,+,+,+), & D(x^+,p)&=3.
\end{align*}
Every leaf strictly matches its center. Conditional on its two matching leaves, a negative-target center choosing $+1$ has field at least $-1/2-1+2=1/2$, and choosing $-1$ gives a field at most $-1/2+1-2=-3/2$. For the positive-target center the corresponding bounds are $1/2-1+2=3/2$ and $1/2+1-2=-1/2$. Thus either center action is stable regardless of the other center, and the four displayed profiles are all and only the equilibria. The profile $x^2$ is uniquely worst and strictly between $x^-$ and $x^+$; moreover $W=6=2L$.
\end{proof}

Table~\ref{tab:interior} lists the four equilibria and their positions in the equilibrium lattice.

\begin{table}[tbp]
\centering
\begin{tabular}{@{}lcc@{}}
\toprule
equilibrium $x$ & $D(x,p)$ & lattice role \\
\midrule
$(-,-,-,-,-,-)$ & 3 & least \\
$(-,+,+,+,-,-)=p$ & 0 & non-extremal \\
$(+,-,-,-,+,+)=-p$ & 6 & unique worst, non-extremal \\
$(+,+,+,+,+,+)$ & 3 & greatest \\
\bottomrule
\end{tabular}
\caption{Complete equilibrium audit for the six-node interior-worst witness.}
\label{tab:interior}
\end{table}

Proposition~\ref{prop:paradox} rules out monotone-submodular arguments beyond the interface-covered regime. In it, pinning a high-degree dissenter changes which coordination pattern is stable downstream. Proposition~\ref{prop:interior} needs no pins; the mixed signs in $p$ make mismatch increase in some coordinates and decrease in others, so $W=L$ fails by the maximum factor in~\eqref{eq:sandwich}, while the worse endpoint still gives a factor-two audit. Neither contradicts Theorem~\ref{thm:decomp}, as both occur away from $W=0$.

\begin{theorem}[Fixed-intervention audit]\label{thm:fixedaudit}
Given $S$ and $B$, deciding whether $W(S)\leq B$ is \coNP-complete. Hardness holds even when $S=\varnothing$, the public graph is unweighted, cubic, and bipartite, its two sides have opposite private opinions, every agent has one weight-two private arc to a public neighbor, and no best-response tie is possible.
\end{theorem}
\begin{proof}
Membership in \coNP{} follows from a direct adverse certificate. If
$W(S)>B$, there is a feasible public profile $x$ such that
$D(x,p)>B$ and
\[
x_iH_i(x)\geq0
\]
for every unpinned vertex $i$. Pin feasibility, the mismatch count, and
all local best-response inequalities can be checked in polynomial time.

For hardness, reduce from \emph{Independent Dominating Set}, which is
NP-complete on cubic bipartite graphs
\citep[Theorem~1]{liu2015independent}. Recall that an independent
dominating set is equivalently a maximal independent set. Let
\[
G=(A\mathbin{\dot\cup}C,E)
\]
be a cubic bipartite graph on $n$ vertices, with target size $k$.
Either bipartition class is an independent dominating set and, by
cubicity, both classes have size $n/2$. Thus instances with
$k\geq n/2$ are trivial, and we map them to the following fixed
yes-instance of the complement audit problem, which lies inside the
restricted class above: take $K_{3,3}$ as the public graph with unit
weights, give one side $p_i=+1$ and the other $p_i=-1$, set every
$\alpha_i=0$ and $S=\varnothing$, and give each agent one weight-two
private arc to a public neighbor, so that $b_i=-2p_i$ as below. Its
only equilibria are the two constant profiles, no tie occurs at any
profile, $\iota(K_{3,3})=3$, and $W(\varnothing)=3>0=B$. In the
remaining instances $k<n/2$.

Use $G$ itself as the public graph with unit edge weights, and set
\[
p_i=
\begin{cases}
+1,&i\in A,\\
-1,&i\in C.
\end{cases}
\]
Set $S=\varnothing$. For each vertex $i$, choose an arbitrary public
neighbor $r(i)$, set $\alpha_i=0$, and add the single private arc
$(i,r(i))$ with weight $u_{i r(i)}=2$. Since every public edge joins
opposite bipartition classes,
\[
b_i=2p_{r(i)}=-2p_i.
\]
The construction uses no additional vertices and leaves the public
graph unchanged.

For a public profile $x$, introduce agreement coordinates
$y_i=p_ix_i$ and let
\[
t_i=\bigl|\{j\in N_G(i):y_j=+1\}\bigr|.
\]
Every public neighbor of $i$ has the opposite private opinion and
$\deg_G(i)=3$. Consequently,
\begin{align*}
p_iH_i(x)
&=p_ib_i+\sum_{j\in N_G(i)}p_ip_jy_j\\
&=-2-\sum_{j\in N_G(i)}y_j
=1-2t_i,
\end{align*}
and hence
\[
x_iH_i(x)=y_i(1-2t_i).
\]
If $y_i=+1$, the best-response inequality holds exactly when $t_i=0$.
If $y_i=-1$, it holds exactly when $t_i\geq1$. Therefore
\[
I(x)=\{i\in V:y_i=+1\}
\]
is independent and dominates every vertex outside it. Conversely, each
independent dominating set $I$ defines an equilibrium by setting
$y_i=+1$ on $I$ and $y_i=-1$ outside $I$. This is a bijection, and it
is tie-free because $1-2t_i$ is never zero.

Let $\iota(G)$ be the minimum size of an independent dominating set.
Since $x_i\neq p_i$ exactly when $y_i=-1$,
\[
W(\varnothing)=\max_I(n-|I|)=n-\iota(G).
\]
Set $B=n-k-1\geq0$. Then
\[
W(\varnothing)>B
\quad\Longleftrightarrow\quad
\iota(G)\leq k.
\]
Thus Independent Dominating Set reduces to the complement of the audit
problem. The complement is NP-hard and belongs to NP by the adverse
certificate above, proving the claim.
\end{proof}

\section{Auditing and Selecting on Trees}

We now show that both auditing and optimal intervention selection are tractable on a public tree despite the failure of extremal sweeps. Fold the entire private layer into the rational fields $b_i$ in~\eqref{eq:field}, and assume unit public weights.

\begin{theorem}[Tree audit]\label{thm:tree}
For an unweighted public tree and a fixed $S$, $W(S)$ is computable in $O(\sum_v\deg(v)^2)$ time and $O(n)$ space.
\end{theorem}
\begin{proof}
Root the tree at $r$. Let $C(v)$ denote the children of $v$. For every non-root $v$ and $q,z\in\{-1,+1\}$, define $M_v(q,z)$ as the maximum mismatch inside the subtree of $v$, subject to:
\begin{enumerate}
\item the parent of $v$ takes action $q$ and $v$ takes action $z$;
\item every pin in the subtree is respected; and
\item every subtree vertex is a best response, except that pins are exempt.
\end{enumerate}
An infeasible state has value $-\infty$.

For a fixed action $z$ of $v$, combine children using a cardinality knapsack. After processing some children, $K(\ell)$ is the maximum sum of their subtree values when exactly $\ell$ processed children take $+1$. Initialize $K(0)=0$. For child $c$, update
\begin{equation}
K_{\mathrm{new}}(\ell+\ind[y=+1])
=\max\left\{K_{\mathrm{new}}(\ell+\ind[y=+1]),
K(\ell)+M_c(z,y)\right\} \label{eq:merge}
\end{equation}
over $y\in\{-1,+1\}$. Let $K_v^z(\ell)$ be the completed table.

If $v\notin S$, its local stability condition is
\begin{equation}
z\left(b_v+q+2\ell-|C(v)|\right)\geq0. \label{eq:treebr}
\end{equation}
If $v\in S$, the state is feasible exactly when $z=p_v$, irrespective of~\eqref{eq:treebr}. Thus
\begin{equation}
M_v(q,z)=\ind[z\ne p_v]
+\max_{\ell:\,\text{locally feasible}}K_v^z(\ell). \label{eq:treedp}
\end{equation}
At the root, omit $q$ from~\eqref{eq:treebr} and maximize over its action.

Proceed by induction on subtree height. For a leaf, the state checks its pin and, if unpinned, its best response to the parent. Its value is exactly its local mismatch, so the invariant holds.

Assume the invariant for every child of $v$. Conditional on $z$, distinct child subtrees have no public edge between them. Their feasible equilibrium extensions are therefore independent except for their root actions. Recurrence~\eqref{eq:merge} considers both actions of each child and, by the induction hypothesis, uses the maximum mismatch attainable below that action. The only way the children jointly affect the best response of $v$ is through their action sum $2\ell-|C(v)|$. Filtering by~\eqref{eq:treebr}, or by the pin constraint, therefore retains exactly all and only equilibrium extensions of the state. Adding the mismatch of $v$ establishes the invariant for $M_v$.

The root has no parent contribution, so its final maximization ranges over exactly all equilibria in $\NE(S)$. This proves the value claim. At a vertex with $d$ children, each of $d$ two-choice knapsack updates scans $O(d)$ counts, for $O(d^2)$ time. Only $O(d)$ temporary entries and four completed values per vertex are needed. Summing over vertices gives the stated bounds. Argmax pointers reconstruct a worst equilibrium with linear additional storage.
\end{proof}

\begin{theorem}[Tree selection]\label{thm:treeselect}
On an unweighted public tree, $\min_{S:\,|S|\leq k}W(S)$ and an attaining intervention are computable in polynomial time, for arbitrary rational effective fields.
\end{theorem}
\begin{proof}
The algorithm summarizes each subtree by a boundary signature and computes
signature tables bottom-up. We define the signatures, give the transition
that builds a parent's table from its children's tables, and then prove
correctness and the polynomial running time.

Root the tree at $r$. For a non-root vertex $v$, let $\pi(v)$ be its
parent, let $C(v)$ be its children, and let $T_v$ be the subtree rooted at
$v$. Write $\bot$ for an infeasible conditional state.

\paragraph{Boundary signatures.}
For a fixed intervention $S_v\subseteq T_v$ and
$q,z\in\{-1,+1\}$, define
\[
 M_v^{S_v}(q,z)
\]
as the maximum number of mismatches in $T_v$ among profiles satisfying all
of the following conditions:
\begin{enumerate}
    \item $x_{\pi(v)}=q$ and $x_v=z$;
    \item every pin in $S_v$ is respected; and
    \item every unpinned vertex in $T_v$ satisfies its weak best-response
    inequality, where $q$ supplies the parent contribution to the field of
    $v$.
\end{enumerate}
If no such profile exists, set $M_v^{S_v}(q,z)=\bot$. The
\emph{boundary signature} of $S_v$ is
\[
 \Gamma_v(S_v)
 =
 \bigl(M_v^{S_v}(q,z)\bigr)_{q,z\in\{-1,+1\}}.
\]
Every finite entry is an integer in $\{0,\ldots,|T_v|\}$. Consequently,
there are at most
\[
 (|T_v|+2)^4=O(n^4)
\]
different signatures at $v$. The table $\mathcal T_v$ stores, for every
attainable signature $\Gamma$, the minimum cardinality
\[
 \kappa_v(\Gamma)
 =
 \min\{|S_v|:\Gamma_v(S_v)=\Gamma\}.
\]
Thus every table entry represents one intervention that is common to all
four boundary conditions; pin sets are never optimized separately for
different pairs $(q,z)$.

For a leaf $v$, the two possible pin statuses initialize the table
directly. If $v$ is unpinned, then
\[
 M_v^\varnothing(q,z)=
 \begin{cases}
   \ind[z\neq p_v],&z(b_v+q)\geq0,\\
   \bot,&z(b_v+q)<0.
 \end{cases}
\]
If $v$ is pinned, its ordinary best-response condition is omitted and
\[
 M_v^{\{v\}}(q,z)=
 \begin{cases}
   0,&z=p_v,\\
   \bot,&z\neq p_v.
 \end{cases}
\]

\paragraph{Transition.}
Suppose one whole signature $\Gamma_c\in\mathcal T_c$ has been selected for
each child $c\in C(v)$, and put $d=|C(v)|$. For a boundary condition
$s=(q,z)$, define
\[
 A_{c,s}^{0}=\Gamma_c(z,z),
 \qquad
 A_{c,s}^{1}=\Gamma_c(z,-z).
\]
The superscript records whether the child agrees with $v$ or takes the
opposite action. If exactly $m$ children take the opposite action, their
action sum is $z(d-2m)$. Hence an unpinned $v$ is stable under $(q,z)$ if
and only if
\[
 z\bigl(b_v+q+z(d-2m)\bigr)\geq0,
\]
or equivalently,
\begin{equation}
 m\leq c_{q,z}:=
 \left\lfloor\frac{d+z(b_v+q)}{2}\right\rfloor .
 \label{eq:tree-selection-capacity}
\end{equation}
The floor and the non-strict inequality are precisely where the weak-tie
convention enters. If $c_{q,z}<0$, the boundary condition is intrinsically
infeasible. If $c_{q,z}\geq d$, it imposes no restriction on the child
actions. Otherwise, it is a proper cardinality constraint with capacity
$c_{q,z}\in\{0,\ldots,d-1\}$.

\emph{Exact cutoff identity.} We use the following elementary identity. Let each item $j$ offer one or
both integer values $A_j^0,A_j^1\in\{0,\ldots,n\}$, with a missing choice
represented by $\bot$. For $0\leq c<d$, define
\[
 F_c(A)=
 \max_{\substack{y_j\in\{0,1\}\\
                  |\{j:y_j=1\}|\leq c}}
       \sum_j A_j^{y_j},
\]
where only finite choices may be used. If some item has both choices equal
to $\bot$, or if more than $c$ items are forced to choice $1$, then
$F_c(A)=\bot$. Otherwise,
\begin{equation}
 F_c(A)=
 \min_{\lambda\in\{0,\ldots,n\}}
 \left[
 c\lambda+
 \sum_j
 \max_{\substack{y\in\{0,1\}\\A_j^y\neq\bot}}
 \bigl(A_j^y-\lambda y\bigr)
 \right].
 \label{eq:tree-selection-cutoff}
\end{equation}

For completeness, let $f$ be the number of items forced to choice $1$ and
let $h=c-f$. For every flexible item put
\[
 \delta_j=A_j^1-A_j^0.
\]
After subtracting the fixed contribution of forced choices and the
all-zero baseline of the flexible items, both sides of
\eqref{eq:tree-selection-cutoff} reduce to
\[
 \text{the sum of the largest at most $h$ positive values among the
 $\delta_j$}
 =
 \min_{\lambda\geq0}
 \left(
 h\lambda+\sum_j\max\{0,\delta_j-\lambda\}
 \right).
\]
Because every $\delta_j$ is an integer in $[-n,n]$, a minimizing
$\lambda$ exists in $\{0,\ldots,n\}$. Moreover, a proposed multiplier
$\lambda$ is minimizing exactly under the following rank test:
\begin{equation}
 \begin{cases}
 |\{j:\delta_j>0\}|\leq h,
     &\lambda=0,\\[2mm]
 |\{j:\delta_j>\lambda\}|
 \leq h\leq
 |\{j:\delta_j\geq\lambda\}|,
     &\lambda>0.
 \end{cases}
 \label{eq:tree-selection-rank}
\end{equation}
This also proves the cutoff identity in the presence of forced actions.

For the selected child signatures, the conditional value at an unpinned
$v$ is therefore
\begin{equation}
 M_v(q,z)=
 \ind[z\neq p_v]+
 F_{c_{q,z}}
 \bigl((A_{c,(q,z)}^0,A_{c,(q,z)}^1)_{c\in C(v)}\bigr),
 \label{eq:tree-selection-parent}
\end{equation}
with the conventions that $F_c=\bot$ for $c<0$, and that for $c\geq d$
the value is the unrestricted sum
\[
 \sum_{c\in C(v)}
 \max\{A_{c,(q,z)}^0,A_{c,(q,z)}^1\},
\]
where the maximum is over finite entries and the entire sum is $\bot$ if
some child has neither action available.

\emph{Simultaneous multiple-choice transition.} It remains to generate all four entries in
\eqref{eq:tree-selection-parent} without enumerating all combinations of
child interventions. This simultaneous step is necessary because the same
pin set must induce all four boundary values.

For every proper boundary condition $s=(q,z)$, enumerate a cutoff
\[
 \lambda_s\in\{0,\ldots,n\}.
\]
There are at most four such conditions, so at most $(n+1)^4$ cutoff tuples.
For a fixed tuple, process the children one at a time. At child $c$, one
whole signature $\Gamma_c\in\mathcal T_c$ is selected once; this same
choice updates the coordinates of every boundary condition.

For each proper condition $s$, the dynamic-programming state records
\[
 \bigl(e_s,f_s,g_s^{>},g_s^{\geq},u_s\bigr),
\]
where:
\begin{itemize}
    \item $e_s$ is a dead bit, equal to one if a selected child has
    $A_{c,s}^0=A_{c,s}^1=\bot$; for bookkeeping, such a child contributes
    zero to the remaining coordinates of this block, which are ignored once
    the dead bit is set;
    \item $f_s$ is the number of selected children forced to the counted
    choice $1$, namely $A_{c,s}^0=\bot$ and $A_{c,s}^1\neq\bot$;
    \item among flexible children,
    \[
      g_s^{>}=
      |\{c:A_{c,s}^1-A_{c,s}^0>\lambda_s\}|,
      \qquad
      g_s^{\geq}=
      |\{c:A_{c,s}^1-A_{c,s}^0\geq\lambda_s\}|;
    \]
    \item
    \[
      u_s=
      \sum_c
      \max_{\substack{y\in\{0,1\}\\A_{c,s}^y\neq\bot}}
      \bigl(A_{c,s}^y-\lambda_s y\bigr).
    \]
\end{itemize}
For an unrestricted condition, the state only needs a dead bit and the
partial sum
\[
 \sum_c\max\{A_{c,s}^0,A_{c,s}^1\}.
\]
The contribution of a child with two infeasible entries is again set to zero
after raising the dead bit.
Intrinsically infeasible conditions require no state coordinates.

The dynamic-programming value attached to one multidimensional state is the minimum sum
\[
 \sum_{c\text{ processed}}\kappa_c(\Gamma_c)
\]
over child-signature choices producing that state. Thus pin cost is stored
as the value of the dynamic program rather than as another coordinate. A transition
chooses one $\Gamma_c$ and simultaneously adds its dead, forced, rank, and
dual-sum contributions for every $s$. Therefore it is impossible for the
choice of the intervention in $T_c$ to depend on $(q,z)$.

After all children have been processed, apply the following terminal test
to each proper condition $s$, with capacity $c_s=c_{q,z}$:
\begin{enumerate}
    \item if $e_s=1$ or $f_s>c_s$, set the corresponding signature entry
    to $\bot$;
    \item otherwise put $h_s=c_s-f_s$ and require the cutoff certificate
    \[
      g_s^{>}\leq h_s
      \quad\text{if }\lambda_s=0,
    \]
    or
    \[
      g_s^{>}\leq h_s\leq g_s^{\geq}
      \quad\text{if }\lambda_s>0;
    \]
    if this test fails, discard this state for the current cutoff tuple;
    \item if the test succeeds, set
    \[
      M_v(q,z)=
      \ind[z\neq p_v]+c_s\lambda_s+u_s.
    \]
\end{enumerate}
The cutoff test is not required when the conditional state is already
infeasible. Every feasible collection of child signatures has at least one
enumerated multiplier satisfying
\eqref{eq:tree-selection-rank}, so discarding nonoptimal multiplier guesses
does not remove any attainable parent signature.

If $v$ is pinned, only $z=p_v$ is feasible and $v$ is exempt from its
ordinary best-response inequality. In this branch,
\begin{equation}
 M_v(q,p_v)=
 \sum_{c\in C(v)}
 \max\{\Gamma_c(p_v,p_v),\Gamma_c(p_v,-p_v)\},
 \qquad
 M_v(q,-p_v)=\bot,
 \label{eq:tree-selection-pinned}
\end{equation}
again treating a child with two infeasible entries as making the entire
state infeasible. The child signatures are still selected by one common
multiple-choice transition, and the total pin cost is
\[
 1+\sum_{c\in C(v)}\kappa_c(\Gamma_c);
\]
the additional one is the pin placed at $v$.

Every resulting four-entry vector is inserted into $\mathcal T_v$, retaining
only its minimum pin cost.

\paragraph{Correctness and running time.}
We prove by induction on subtree height that $\mathcal T_v$ contains exactly
the attainable boundary signatures and stores the minimum pin cost of each.

Soundness follows because every transition chooses one signature, and hence
one realizing pin set, in each disjoint child subtree. Their union, together
with the single chosen pin status of $v$, is one intervention common to all
four boundary conditions. Conditional on $(q,z)$, child subtrees interact
only through the actions of their roots. Equation
\eqref{eq:tree-selection-capacity} is exactly the remaining best-response
condition at $v$, and the cutoff identity computes exactly the maximum
mismatch over all feasible child-root actions. Hence every generated vector
is the true signature of its realizing intervention.

Conversely, let $S_v\subseteq T_v$ be any intervention. It determines one
pin status for $v$ and one signature $\Gamma_c(S_v\cap T_c)$ at every child.
By induction, every child table contains that signature. Replacing
$S_v\cap T_c$ by a minimum-cost representative of the same signature
preserves all four conditional values and cannot increase the pin cost.
For every feasible proper boundary condition, the cutoff identity supplies
a multiplier in $\{0,\ldots,n\}$ satisfying the terminal rank test. The
corresponding cutoff tuple and simultaneous dynamic program therefore reconstruct the
same parent signature. Thus every attainable signature is generated, and
minimum-cost retention gives its exact minimum pin cost.

\emph{Root and optimization.} At the root there is no parent action. If $d=|C(r)|$, the capacity for root
action $z$ becomes
\[
 c_{r,z}=
 \left\lfloor\frac{d+zb_r}{2}\right\rfloor .
\]
Apply the same simultaneous construction to the two root conditions
$z\in\{-1,+1\}$. It produces a pair
\[
 R_S=\bigl(R_S(-1),R_S(+1)\bigr),
\]
where $R_S(z)$ is the maximum mismatch among equilibria with $x_r=z$, or
$\bot$ if no such equilibrium exists. Hence
\[
 W(S)=
 \max\{R_S(z):R_S(z)\neq\bot\}.
\]
At least one entry is finite because every restricted game is an exact
potential game and therefore has a pure equilibrium. The decision instance
is accepted exactly when a root pair has stored pin cost at most $k$ and
all its finite entries are at most $B$. Back-pointers recover a realizing
intervention. Minimizing the displayed maximum over root pairs of cost at
most $k$ gives an intervention minimizing $W$, while minimizing stored cost
over pairs whose maximum is at most $B$ gives a minimum-cardinality
intervention for tolerance $B$.

\emph{Polynomial running time.} A child table contains at most $(n+2)^4=O(n^4)$ signatures, and there are at
most $(n+1)^4=O(n^4)$ cutoff tuples. For one proper boundary condition,
$e_s$ has two values, each of $f_s,g_s^{>},g_s^{\geq}$ has $O(n)$ values,
and $u_s$ lies in $[-n^2,n^2]$, because it is a sum of at most $n$ terms,
each in $[-n,n]$. Thus one condition has $O(n^5)$ possible coordinate
blocks, and all four conditions together have at most $O(n^{20})$ states
for a fixed cutoff tuple.

A direct implementation therefore uses at most
\[
 O(n^{30})
\]
arithmetic transitions over the entire tree: at each vertex, process at
most $n$ children, branch over $O(n^4)$ signatures per child, maintain
$O(n^{20})$ states, and enumerate $O(n^4)$ cutoff tuples.

All signature values, counts, dual sums, and pin costs have
$O(\log n)$ bits. The rational fields are used only to compute the exact
floors in \eqref{eq:tree-selection-capacity}; those operations have bit
complexity polynomial in their binary input length. Neither $k$ nor $B$ is
used as a state-space dimension. Hence the running time is polynomial in the
input length, not pseudo-polynomial.
\end{proof}

Back-pointers in the tree audit also return a worst equilibrium. With nonnegative integer public weights, the audit runs in pseudo-polynomial time.

To see this, replace $\ell$ in the proof of Theorem~\ref{thm:tree} by the total weight of positive-child edges. Put
\[
D_v=\sum_{c\in C(v)}w_{vc}.
\]
The child contribution is $2\ell-D_v$ and the parent contribution is $w_{v\pi(v)}q$. The resulting pseudo-polynomial running time is
\[
O\!\left(n+\sum_v|C(v)|(D_v+1)\right),
\]
where the additive term and the $+1$ cover vertices all of whose incident weights vanish. In particular, the audit runs in polynomial time whenever the public weights are bounded by a polynomial in $n$.

In the same audit, heterogeneous positive mismatch losses $r_v$ require only replacing $\ind[z\ne p_v]$ in~\eqref{eq:treedp} by $r_v\ind[z\ne p_v]$.

\section{Selecting Interventions Under Tolerance}

For general $B$, \RHI{} has the quantifier form
\begin{equation}
\exists S,\ |S|\leq k:\quad
\forall x\in\NE(S),\ D(x,p)\leq B. \label{eq:quantifier}
\end{equation}
Its single alternation places \RHI{} at the second level of the polynomial hierarchy~\citep{stockmeyer1976polynomial}.

To analyze~\eqref{eq:quantifier}, introduce Boolean pin variables $s_i$ and public-action variables $x_i$. A bad equilibrium satisfies
\begin{equation}
\Bad(s,x)=\mathrm{Pin}(s,x)\wedge\mathrm{BR}(s,x)
\wedge D(x,p)>B, \label{eq:bad}
\end{equation}
where $\mathrm{Pin}$ requires $s_i=1\Rightarrow x_i=p_i$, and $\mathrm{BR}$ requires~\eqref{eq:br} only when $s_i=0$. The intervention question is
\begin{equation}
\exists s:\ |s|\leq k\ \wedge\ \forall x:\ \neg\Bad(s,x). \label{eq:qbf}
\end{equation}
Each local pin/best-response predicate at $i$ has scope
\begin{equation}
C_i=\{s_i,x_i\}\cup\{x_j:j\in N_i^E\}. \label{eq:scope}
\end{equation}
The proof of Theorem~\ref{prop:qbf} uses the following two lemmas.

\begin{lemma}[Monotone quantified DNF]\label{lem:monotone-qdnf}
The following problem is $\Sigma_2^P$-complete: given disjoint variable
sets $X,Y$ and a DNF formula $\Phi(X,Y)$ whose terms have size at most
three and are each either all-positive or all-negative, decide whether
\[
    \exists X\ \forall Y\; \Phi(X,Y)
\]
is true.
\end{lemma}

\begin{proof}
Membership is immediate.  For hardness, begin with the standard
$\exists\forall$-3DNF problem~\citep{wrathall1976complete}.  We may assume that each term contains
distinct variables: contradictory terms can be deleted and duplicate
literals can be contracted.  Put $\Psi=\neg\Phi$, so that $\Psi$ is a
3CNF.  Consider a mixed clause
\[
    C=P\vee N,
\]
where $P$ is the disjunction of its positive literals and $N$ is the
disjunction of its negative literals.  Introduce a fresh variable $z_C$
and replace $C$ by
\[
    (P\vee z_C)\wedge(N\vee\neg z_C).
\]
For every fixed assignment of the old variables, the replacement is
satisfiable in $z_C$ if and only if $C$ is true.  Using a distinct
$z_C$ for each mixed clause therefore gives a CNF $\Psi'$ such that
\[
    \Psi(X,Y)\quad\Longleftrightarrow\quad
    \exists Z\;\Psi'(X,Y,Z).
\]
Consequently,
\[
 \exists X\ \forall Y\;\Phi(X,Y)
 \quad\Longleftrightarrow\quad
 \exists X\ \forall(Y,Z)\;\neg\Psi'(X,Y,Z).
\]
Every clause of $\Psi'$ is all-positive or all-negative, so every term
of $\neg\Psi'$ is monotone.  A mixed clause of size at most three is
split into clauses of size at most three, and pure clauses are left
unchanged.
\end{proof}

\begin{lemma}[Local-predicate width]\label{lem:width}
If $G^E$ has treewidth $t$ and maximum degree $\Delta$, the primal graph of the local predicates in~\eqref{eq:bad} has a tree decomposition of width at most $(\Delta+1)(t+1)$.
\end{lemma}
\begin{proof}
Start with a width-$t$ tree decomposition of $G^E$. Replace each original bag $X$ by
\[
X'=\bigcup_{v\in X}N[v].
\]
The new bag has size at most $(\Delta+1)(t+1)$. Any two public variables occurring in one scope belong to $N[i]$ and therefore occur together in every expanded bag whose original bag contains $i$.

It remains to check connectedness. For a public vertex $u$, the expanded bags containing $u$ are exactly the union of the original bag-subtrees for vertices in $N[u]$. The subtree for $u$ intersects that for each neighbor $v$ because some original bag contains the edge $uv$. Their union is connected. Finally, choose a bag containing $N[i]$ and attach a leaf bag $N[i]\cup\{s_i\}$. This covers~\eqref{eq:scope}; each $s_i$ occurs in one connected bag set. The claimed width follows, up to the conventional subtraction of one.
\end{proof}

\begin{theorem}[Selection complexity and bounded width]\label{prop:qbf}
\RHI{} is $\Sigma_2^P$-complete. Let $G^E$ have maximum degree $\Delta$ and treewidth $t$, and put $h=(\Delta+1)(t+1)+1$. The problem is solvable in
\[
(B+3)^{2^{O(h)}}n^{O(1)}
\]
time, and hence is FPT in $(\Delta,t,B)$. Without parameterizing $B$, the same algorithm runs in $n^{2^{O(h)}}$ time, placing the problem in XP for $(\Delta,t)$.
\end{theorem}
\begin{proof}
We prove membership, hardness, and the bounded-width algorithm in turn.

\paragraph{Membership.}
Both $s$ and $x$ have $n$ coordinates. Given them, the matrix of~\eqref{eq:qbf} is evaluable in polynomial time: $|s|\leq k$ and $\mathrm{Pin}$ are checked coordinatewise, $\mathrm{BR}$ checks~\eqref{eq:br} at each unpinned agent, and $D(x,p)$ is a count. Hence~\eqref{eq:qbf} is an $\exists\forall$ formula with polynomially bounded quantifiers and a polynomial-time matrix, so \RHI{} lies in $\Sigma_2^P$~\citep{stockmeyer1976polynomial}.

\paragraph{Hardness.}
We prove slightly more. Hardness holds with nonnegative integer public weights of polynomial magnitude and with $\alpha_i=0$ for every agent. Moreover, under every intervention $S$ with $|S|\leq k$, every unpinned agent has a strict best response at every equilibrium of the constructed instance. In this part of the proof, $q$, $L$, $\lambda$, $F$, $H$, $M$, and $C_v$ denote the gadget quantities defined below, not the quantities with the same names elsewhere in the paper.
Reduce from Lemma~\ref{lem:monotone-qdnf}.  Let
$\Phi(X,Y)$ have $m\ge1$ terms, let $k=|X|\ge1$, and regard the fresh
variables introduced in Lemma~\ref{lem:monotone-qdnf} as members of
$Y$.  An unused existential variable handles the case $|X|=0$, and
empty DNFs are identically false, so they are mapped to a fixed
no-instance.  Set
\[
\begin{gathered}
 R=k+1,\qquad L=2k+4,\qquad q=L/2=k+2,\qquad F=mR,\\
 H=F+1,\qquad
 \lambda=H(L-1)+F+1,\qquad
 M=L\lambda+1.
\end{gathered}
\]

\emph{Variable blocks.} For every $v\in X\cup Y$, create a block $C_v$ of $L$ agents.  Of
these, $q$ have private opinion $+1$ and $q$ have private opinion
$-1$.  Give every block agent effective field zero, and make $C_v$ a
public clique whose edges all have weight $H$.

For every existential variable $v\in X$, add two controller agents
$T_v,F_v$ with
\[
 (p_{T_v},b_{T_v})=(+1,-M),
 \qquad
 (p_{F_v},b_{F_v})=(-1,+M).
\]
Join each controller to every member of $C_v$ by a public edge of
weight $\lambda$.

\emph{Term detectors.} For every term $Q$ of $\Phi$, create $R$ detector copies.  A detector
is joined by a unit-weight public edge to every member of $C_v$ for
every variable $v$ occurring in $Q$.  If $Q$ is an all-positive term
of arity $r$, give each copy
\[
       p=+1,\qquad b=-(r-1)L.
\]
If $Q$ is an all-negative term of arity $r$, give each copy
\[
       p=-1,\qquad b=+(r-1)L.
\]
There are no other public edges.  The intervention budget is $k$, and
we set
\[
 C_0=q|X\cup Y|+2k,
 \qquad
 B=C_0+(m-1)R.
\]

We first establish the equilibrium correspondence for an arbitrary
intervention $S$ with $|S|\le k$.

\emph{Controllers and block states.} An unpinned $T_v$ has field at most
$-M+L\lambda=-1$, and an unpinned $F_v$ has field at least
$M-L\lambda=1$.  Thus their unpinned actions are always $-1$ and
$+1$, respectively.  Their combined input to $C_v$ is therefore zero
if neither or both are pinned, $+2\lambda$ if only $T_v$ is pinned,
and $-2\lambda$ if only $F_v$ is pinned.

All unpinned members of a block use the same action.  Indeed, their
external fields are identical.  If an unpinned $u$ used $+1$ and an
unpinned $v$ used $-1$, write $A$ for their common external field plus
the contribution of $C_v\setminus\{u,v\}$.  The best-response
conditions would require simultaneously
\[
        A-H\ge0
        \qquad\text{and}\qquad
        A+H\le0,
\]
which is impossible.  Since $L>k$, every block contains an unpinned
agent; denote the common unpinned action by $z_v$.

When the controller inputs cancel, either value of $z_v$ is a strict
best response.  In fact, among the other block agents at most $k$ can
be pinned against $z_v$, so the signed clique contribution is at least
\[
       H(L-1-2k)=3H.
\]
The total detector feedback has magnitude at most $F$, and
$3H-F>0$.  If exactly one controller is pinned, then
\[
 2\lambda>H(L-1)+F
\]
forces $z_v=+1$ when $T_v$ is pinned and $z_v=-1$ when $F_v$ is
pinned.  Hence a singly pinned controller fixes its existential
variable, whereas a universal block, or an existential block with
neither or both controllers pinned, retains both logical values.

\emph{Detector states.} Put $Z_v=\sum_{i\in C_v}x_i$.  Relative to the logical block value,
pins can change the sum over all blocks of one term by at most
$2k$, because $k$ is the global pin budget.  For an all-positive term
of arity $r$, its unpinned detector field is
\[
       \sum_{v\in Q}Z_v-(r-1)L.
\]
If every $z_v=+1$, this field is at least
$L-2k=4$; if some $z_v=-1$, it is at most
$2k-L=-4$.  Thus the detector uses $+1$ exactly when the term is true.
For an all-negative term the field is
\[
       \sum_{v\in Q}Z_v+(r-1)L,
\]
which is at most $2k-L=-4$ when every $z_v=-1$ and at least
$L-2k=4$ otherwise.  Its action is therefore $-1$ exactly when the
term is true.  In both cases an unpinned detector is aligned with its
private opinion exactly when its term is true; a pinned detector is
aligned by definition.

The preceding strict inequalities also prove the converse: every
logical assignment consistent with the singly pinned controllers
extends to an equilibrium by assigning each unpinned block its
logical value and each unpinned detector its prescribed action.
Together with block unanimity and the fixed controller actions, this
describes all equilibria.  Notice in particular that pins outside the
controllers do not remove either logical value of a free block.

\emph{Mismatch gap.} Without pins, a variable block contributes exactly $q$ mismatches for
either logical value, and the two controllers of an existential
variable contribute two mismatches.  Pinning a block agent or a
controller can reduce this baseline by at most one.  If the logical
assignment falsifies $f$ terms, the detector baseline is $fR$, and
each detector pin can reduce this baseline by at most one.  Hence
every corresponding equilibrium satisfies
\[
     C_0+fR-|S|
     \ \le\
     D(x,p)
     \ \le\
     C_0+fR.                                      \tag{*}
\]

Suppose first that the quantified formula is true, and fix a witnessing
assignment to $X$.  For each $v\in X$, pin $T_v$ when $v$ is true and
pin $F_v$ when $v$ is false.  This uses exactly $k$ pins and fixes the
existential blocks to that assignment.  Every remaining equilibrium
corresponds to some assignment of $Y$, under which $\Phi$ is true.
At least one term is therefore true, so $f\le m-1$ and~$(*)$ gives
$D(x,p)\le B$.

Conversely, suppose that some $S$, $|S|\le k$, satisfies $W(S)\le B$.
If a logical completion consistent with its singly pinned controllers
made $\Phi$ false, then $f=m$ and the equilibrium supplied above would
satisfy
\[
 D(x,p)\ge C_0+mR-k
          =B+(R-k)
          =B+1,
\]
a contradiction.  Thus every consistent logical completion satisfies
$\Phi$.  Choose arbitrary values for the existential variables not
fixed by a singly pinned controller.  The resulting assignment to
$X$ makes $\Phi$ true for every assignment to $Y$, proving the
quantified formula true.

It remains only to realize the stated fields in the original two-layer
model.  Set every $\alpha_i=0$.  Each variable block contains $q\geq3$
agents of each private sign.  For every nonzero prescribed $b_i$, add
one directed private edge of weight $|b_i|$ from $i$ to any block agent
whose exogenous private opinion is $\operatorname{sign}(b_i)$.  Several
sources may share one target: a private edge $(i,j)$ enters only the
constant $u_{ij}p_j$ in $b_i$, so it leaves $b_j$ and every best
response of $j$ untouched.  All private weights are nonnegative and
this contributes exactly $b_i$ without adding strategic coupling.
The construction has polynomial size, and $H,\lambda,M$ have
polynomial magnitude.  All displayed best-response margins are
strict, completing the reduction.

\paragraph{Bounded width.}
Make the decomposition from Lemma~\ref{lem:width} nice, root it at an empty bag, and add a constraint node for every local relation~\eqref{eq:scope}. Each bag has at most $h$ variables. At a decomposition node $a$, variables that occur below $a$ but not in its bag are fully internal by connectedness. Separate both bag and internal variables into pin variables and public variables.

Fix a boundary pin assignment $\sigma$ and one common assignment $\rho$ to the internal pins. Its \emph{signature} is a function $f_\rho^\sigma$ on boundary public assignments $\tau$. The value $f_\rho^\sigma(\tau)$ is the maximum number of mismatching internal public variables among extensions satisfying all constraints introduced below $a$, capped at $B+1$; write $\bot$ when no such extension exists. For every pair $(\sigma,f)$, the table stores the minimum number of selected internal pins among all $\rho$ inducing the entire function $f$. This is the invariant.

Introduce-variable nodes lift the table. A constraint node replaces $f(\tau)$ by $\bot$ whenever its local relation fails under $(\sigma,\tau)$. When a public variable $x_i$ is forgotten, set
\[
f'(\tau)=\max_{z\in\{-1,+1\}}
\min\{B+1,f(\tau,x_i=z)+\ind[z\ne p_i]\},
\]
ignoring $\bot$ terms. When a pin variable $s_i$ is forgotten, remove it from $\sigma$ and add $\sigma(s_i)$ to the stored cost. The two choices of $s_i$ produce two whole signatures; they are kept separate unless the whole functions agree. Consequently the pin choice cannot depend on a later boundary public assignment.

At a join, pair child entries with the same boundary pin assignment. Conditional on a boundary public assignment $\tau$, the two internal regions are independent, so their maximum mismatches add. The joined signature is therefore the pointwise capped sum of the child signatures, with value $\bot$ if either child is infeasible; stored pin costs add. These transitions establish the invariant by induction.

At the empty root, a signature is one scalar: the maximum mismatch over all equilibria for one fixed global intervention. Its stored value is the minimum number of pins realizing that scalar. Accept exactly when some root scalar is at most $B$ and its cost is at most $k$.

There are at most $2^h$ boundary pin assignments and $2^h$ boundary public assignments. Since a capped signature takes values in $\{\bot,0,\ldots,B+1\}$, there are at most $(B+3)^{2^h}$ signatures. Even quadratic join enumeration is absorbed by $(B+3)^{2^{O(h)}}$, proving the first bound. Using the uncapped range $\{\bot,0,\ldots,n\}$ instead gives $n^{2^{O(h)}}$ time.
\end{proof}

The signature must be a whole function. A single mismatch counter would not suffice, because different boundary public assignments can have different worst internal extensions; this is why the number of signatures is doubly exponential in $h$. Nor can the pin cost be minimized separately for each boundary public assignment: the pins would then depend on the public assignment, which evaluates $\forall x\,\exists s$ instead of the required $\exists s\,\forall x$.

For $B=0$, Theorem~\ref{thm:decomp} collapses the universal equilibrium quantifier to two progressive closures, explaining why exact alignment is in NP despite $\Sigma_2^P$-completeness at general tolerance.

\section{Scope of the Structural Boundary}

The two-cascade theorem uses an exact target, hard pins, and nonnegative symmetric public influence. A Hamming ball around mixed-sign $p$ is not a lattice interval, and subsidies or antagonistic influence change the structure. Propositions~\ref{prop:potential}--\ref{prop:directional} and Theorems~\ref{thm:decomp}--\ref{thm:interface} allow any nonnegative symmetric public weights, and Propositions~\ref{prop:paradox}--\ref{prop:interior} already hold on unweighted trees. The linear time in Proposition~\ref{prop:extremal} and the algorithms of Corollary~\ref{cor:hardness} and Theorems~\ref{thm:tree}--\ref{thm:treeselect} assume unit public weights. Every positive result allows an arbitrary private layer, which enters only through $b_i$. Hardness results and counterexamples remain valid in any more general model, whereas our algorithms and bounds use binary opinions, nonnegative influence, and an undirected public graph. We address only pure Nash equilibria; the potential ensures existence, but we make no claim about mixed or noisy dynamics. Bounded width is FPT only with $B$ parameterized and XP in $(\Delta,t)$ otherwise; the polynomial tree-selection exponent is unoptimized.

\paragraph{Computational proof audit.}
Enumeration passed 50,000 decomposition tests; 20,000 interface, fixed-audit, and tree-audit tests each; and 8,250 complete plus 6,000 random tree-selection tests. The hardness gadgets were checked under arbitrary pins: over all public profiles at the smallest sizes, and beyond them over block-unanimous profiles, in which all unpinned agents of a block act alike (proof of Theorem~\ref{prop:qbf}). The tree-selection audit validates the signature invariant and the cutoff identity, not the polynomial transition. Protocols are documented with the code at \url{https://doi.org/10.5281/zenodo.24867469}.

\section{Discussion and Conclusion}

Exact alignment admits short, sign-separated certificates; partial robust alignment is nonmonotone and cannot be summarized by extremal equilibria. Thus an intervention must explain both its selected agents and its guarantee. As an example of a pin, a company could learn $p$ through a confidential survey and protect selected employees who speak up; $p$ is needed only to choose them and to compute the guarantee. Such protection acts as a pin only if it ensures $x_i=p_i$, for example by removing public pressure on $i$ when its conviction outweighs the opposing pull of trusted contacts. We assume that $p$ is accurate and fixed; consent, misreporting, and enforcement are not modeled, and uncertain private opinions are a natural extension. Open questions include hardness on bounded-degree unweighted graphs, a low-exponent tree-selection algorithm, and parameterization by the number of uncovered cross-sign edges.

\section*{Acknowledgments}
The work of Chi Zhao was supported by the Russian Science Foundation under Grant No.~26-71-10019.

\bibliographystyle{aaai2027}
\bibliography{references}

\end{document}